\documentclass[11pt,a4paper]{article}

\usepackage{amsmath}
\usepackage{amssymb}
\usepackage{mathtools}
\usepackage{graphicx}
\usepackage{authblk}
\usepackage{placeins}
\usepackage{booktabs}
\usepackage[separate-uncertainty=false,multi-part-units=single]{siunitx}
\usepackage[colorlinks=true,linkcolor=blue,citecolor=blue,urlcolor=blue]{hyperref}
\usepackage[margin=25mm]{geometry}
\usepackage[numbers,sort&compress]{natbib}

\providecommand{\doi}[1]{}
\renewcommand{\doi}[1]{%
  doi:\space\href{https://doi.org/#1}{%
    \begingroup\urlstyle{rm}\nolinkurl{#1}\endgroup}%
}

\title{Centroid shifts in specular neutron reflection from thin films}

\author[1]{Tatsuro Oda\thanks{ORCID: \href{https://orcid.org/0000-0002-0918-4382}{0000-0002-0918-4382}.}}

\author[2,3]{Hitoshi Endo}
\author[4]{Masahiro Hino}

\affil[1]{Institute for Solid State Physics, The University of Tokyo}
\affil[2]{Institute of Materials Structure Science, High Energy Accelerator Research Organization}
\affil[3]{J-PARC Center, High Energy Accelerator Research Organization}
\affil[4]{Institute for Integrated Radiation and Nuclear Science, Kyoto University}

\date{}

\begin{document}
\maketitle

\begin{abstract}
We analyze the deformation of neutron beam profiles upon
specular reflection from thin films in terms of the moments
of the reflectivity-weighted angular distribution. 
Time-of-flight reflectivity measurements show sign-changing, 
millimetre-scale centroid shifts across the reflectivity minima, 
accompanied by broadening of the reflected beam. 
Incorporating position--angle correlations into an effective
propagation distance allows us to calculate the spatial centroid
shift using simple integrals over the angular distribution. 
A simultaneous fit to the reflectivity and centroid data captures 
the momentum-transfer dependence of the centroid shifts with shared 
structural and beam parameters. 
The centroid shift complements reflectivity measurements by 
constraining the effective angular spread of the incident beam.
\end{abstract}

\section{Introduction}
\label{sec:introduction}

When reflectivity varies across the angular spread of a finite beam,
it can reshape the reflected beam profile.

In optics, the modification of the angular spectrum of a finite beam
at an interface has been studied in the context of Fresnel filtering
and the angular Goos--H\"anchen shift~\cite{Gotte2013Filtering}. 
Angular shifts on reflection have been investigated both
analytically and experimentally, particularly near Brewster
incidence~\cite{Chan1985, Aiello2009Brewster, Merano2009Angular}.
Changes in the centroid position and beam width have also
been studied in terms of beam moments
~\cite{Berbel2018Moments, Polles2016}. 
In neutron reflectometry, deformation of the reflected beam profile
has been recognized, and position-resolved $q_z$ assignment
methods have been used~\cite{Hamilton1990, Hamilton1994,
RN833, Dubey2011, Stahn2012, RN827, Stahn2016}.

In many beam-reflection experiments, angular shifts are inferred
from spatial displacements measured at a detector. 
However, the detected position depends on both the reflection
point on the sample and the reflection angle. 
These two variables can be correlated through slit collimation
and sample acceptance.  
We therefore account for their joint distribution 
in relating the angular moments to the spatial deformation of 
the reflected beam. 
Nevertheless, if the mean reflection position varies approximately 
linearly with incidence angle, the position–angle correlation can 
be absorbed into an effective propagation distance $L$. 
The centroid shift at the detector can then be calculated by 
integrating over angle alone: 
\begin{equation}
\Delta x_c(\lambda)
\simeq
L\,
\frac{\displaystyle\int \delta\theta\,P_0(\theta)\,
R(\theta,\lambda)\,\mathrm{d}\theta}
{\displaystyle\int P_0(\theta)\,
R(\theta,\lambda)\,\mathrm{d}\theta}.
\label{eq:intro_centroid_moment}
\end{equation}
The effect of the position--angle correlation is incorporated
into an effective distance $L=L_{\mathrm{sd}}+a$,
where $L_{\mathrm{sd}}$ is the sample-to-detector distance
and $a$ accounts for the correlation.
Here, $P_0(\theta)$ is the normalized incident angular
distribution, $\delta\theta=\theta-\theta_0$ is the deviation
from its mean $\theta_0$, and $R(\theta,\lambda)$
is the sample reflectivity.

We first present the experimental results of beam-profile deformations in 
Sec.~\ref{sec:observations} and then provide a formulation 
of the centroid shift and beam-width variation in Sec.~\ref{sec:formulation}.    
In Sec.~\ref{sec:experimental_results}, 
we show how well this model reproduces the experimental results. 
Details of the analytical derivations are given in the Appendices~\ref{app:acceptance}--\ref{app:second_moment}.

\section{Experimental observations}
\label{sec:observations}

\subsection{Sample and beam geometry}
Measurements were conducted on BL06 at the Materials and Life Science
Experimental Facility (MLF) at Japan Proton Accelerator Research 
Complex (J-PARC)~\cite{QBS}.
The sample was a Ni film deposited on Si by ion-beam sputtering~\cite{Hino2015}.

\begin{figure}[htbp]
  \centering
  \includegraphics[width=9cm]{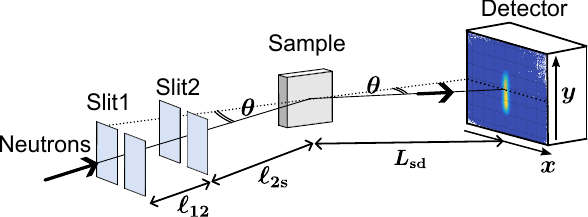}
  \caption{Schematic of the neutron reflectometry setup (not to scale).}
  \label{fig:setup}
\end{figure}

Figure~\ref{fig:setup} shows the schematic of the experimental setup. 
The sample-to-detector and source-to-detector distances were
$L_{\mathrm{sd}}=\qty{1.356}{\meter}$ and
$L_{\mathrm{0d}}=\qty{23.64}{\meter}$, respectively.
The wavelength range was \qtyrange{3.5}{13}{\angstrom}.
The nominal incident angles were $1.0^\circ$ and $1.5^\circ$,
covering a combined $q_z$ range of \qtyrange{0.017}{0.10}{\per\angstrom}.
Two slits separated by $\ell_{12}=\qty{4.2}{\meter}$ collimated the beam.
The upstream slit width was $w_1=\qty{2.0}{\milli\meter}$. The downstream slit,
$\ell_{2\mathrm{s}}=\qty{0.2}{\meter}$ upstream of the sample, was
$w_2=\qty{0.8}{\milli\meter}$ wide at $1.0^\circ$ and
$w_2=\qty{1.25}{\milli\meter}$ wide at $1.5^\circ$.
The position-sensitive detector used a ${}^{6}$Li-glass scintillator
and a photomultiplier tube~\cite{Hirota2005, Nemoto2022}. Its active area
was $\qty{45}{\milli\meter}\times\qty{45}{\milli\meter}$, with a spatial resolution
of approximately \qty{0.5}{\milli\meter}.

\subsection{Wavelength-dependent beam profiles}
\label{subsec:profile_results}

\begin{figure}[htbp]
\centering
\includegraphics[width=8cm]{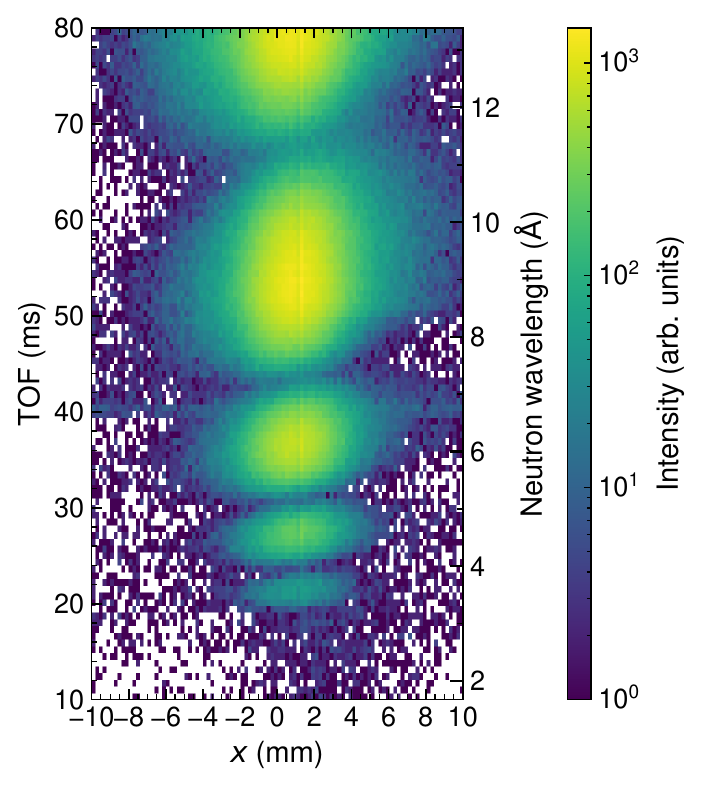}
\caption{Measured neutron intensity as a function of detector 
position $x$ and time of flight (TOF) at a nominal incident 
angle of \qty{1.5}{\degree}. }
\label{fig:h2tx}
\end{figure}

\begin{figure}[htbp]
\centering
\includegraphics[width=8cm]{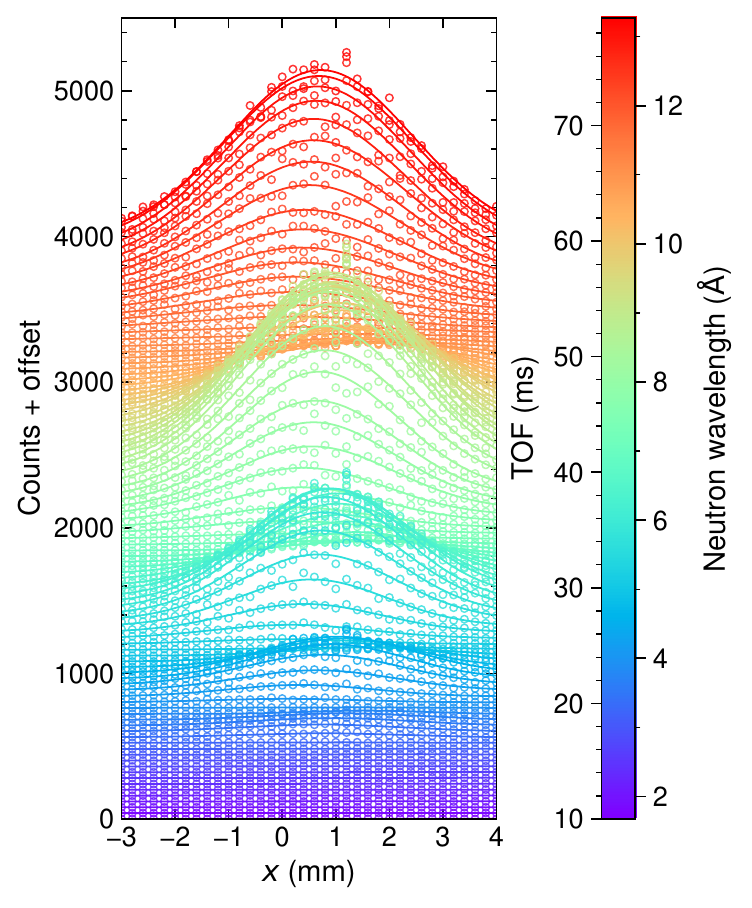}
\caption{Vertically offset $x$ profiles (circles) and fits (solid
curves) for successive TOF bins. The color bar gives TOF and wavelength.}
\label{fig:stackedx}
\end{figure}

Figure~\ref{fig:h2tx} shows the time-of-flight (TOF), or wavelength 
dependence of the
reflected intensity along $x$ at $\theta_0=1.5^\circ$. Counts were
integrated over \qty{10}{\milli\meter} along $y$, perpendicular to
the reflection plane. Gaussian fits to the profiles in
Fig.~\ref{fig:stackedx} provide estimates of the centroid and beam width
from the fitted center and standard deviation, respectively.

\begin{figure}[htbp]
\centering
\includegraphics[width=8cm]{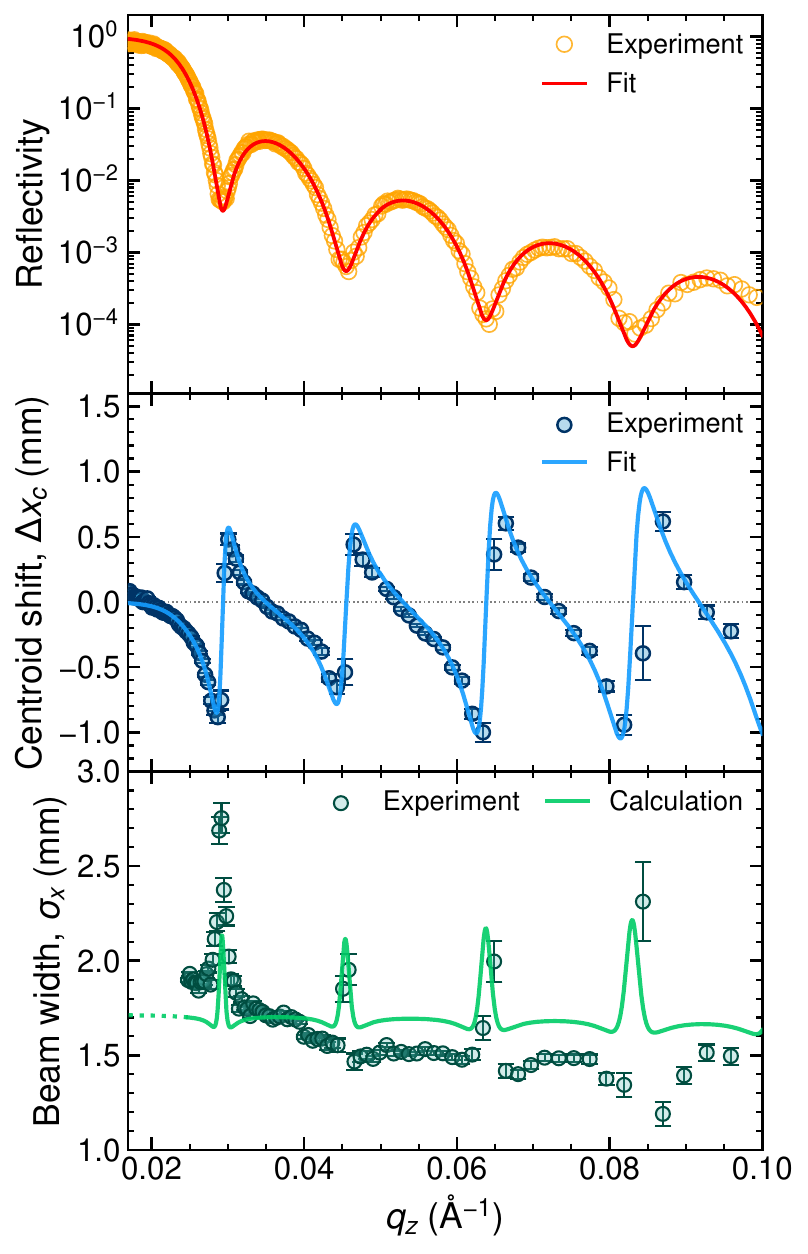}
\caption{Measured $q_z$ dependence of the reflectivity $R$ (top), 
centroid shift $\Delta x_c$ (middle), and reflected-beam width 
$\sigma_x$ (bottom). 
The curves in the top and middle panels represent a simultaneous 
fit using a single-layer model. 
In the middle panel, centroid shifts are measured relative to a 
fitted offset $x_{\mathrm{offset}}$ shared by both angle settings.
The bottom panel contains only the $\theta_{0}=1.5^\circ$ data. 
Its calculation uses the joint-fit parameters and a separately 
fitted constant spatial baseline. The dotted curve in the bottom panel
extrapolates the $1.5^\circ$ width calculation below the measured width range. The fitting procedure and parameters are described 
in Sec.~\ref{sec:experimental_results}.}
\label{fig:tof-mu-sigma}
\end{figure}

The observed reflectivity, centroid shift, and reflected-beam 
width are shown together in Fig.~\ref{fig:tof-mu-sigma} as a 
function of nominal momentum transfer $q_z=(4\pi/\lambda)\sin\theta_0$. 
The reflectivity was obtained by normalizing the reflected intensity to the direct-beam intensity at each wavelength.
The centroid shift reverses sign across the reflectivity minima, and the reflected beam broadens near them. 
For $R$ and $\Delta x_c$, the datasets measured at $\theta_0=1^\circ$ and $1.5^\circ$ were combined at 
$q_z=\qty{0.05}{\per\angstrom}$.
For $\sigma_x$, only the $\theta_0=1.5^\circ$ data are shown 
because the different slit settings produce substantial 
differences in the reflected-beam width. 

\FloatBarrier

\section{Formulation of centroid shifts}
\label{sec:formulation}
\subsection{Position--angle correlations and the effective distance}
\label{subsec:definition}

\begin{figure}[htbp]
\centering
\includegraphics[width=8cm]{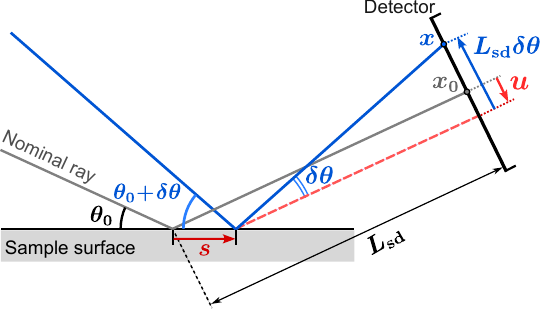}
\caption{Schematic of the detected position $x$ on the 
detector coordinate.  Reflection point displacement $s$ contributes 
as a shift $u=-s \sin\theta_0$ on the detector plane, whereas an 
angular deviation $\delta \theta$ contributes as 
$(L_{\rm sd}-s\cos\theta_0)\tan\delta\theta \simeq L_{\mathrm{sd}}\delta\theta$. The resulting shift is $x-x_0 \simeq u +L_{\mathrm{sd}}\delta\theta $. Here we assumed $|s| \ll L_{\mathrm{sd}}$ and $|\delta \theta| \ll 1$. Angles are exaggerated
for clarity.}
\label{fig:reflection_plane}
\end{figure}
Let $\theta$ denote the incident angle and 
$\delta\theta \coloneq \theta-\theta_0$,  where $\theta_0$ is the mean incident angle, taken to coincide with the nominal setting. 
Positive $\delta\theta$ corresponds to steeper incidence. 
As illustrated in Fig.~\ref{fig:reflection_plane}, the detected
position depends on both the incident angle and the reflection point.  
We consider the displacement of the reflection point along 
the sample surface from the nominal reflection point, denoted by $s$, 
taken as positive in the downstream direction. 
Define its signed projection onto the detector coordinate as $u=-s\sin\theta_0$. 
We describe the incident beam by the normalized joint distribution $P_0(u,\theta)$.
Its angular marginal is
\begin{equation}
P_0(\theta)=\int P_0(u,\theta)\,du.
\end{equation}
Throughout the present analysis, we neglect wavelength dependence of $P_0(u,\theta)$.

For a flat, laterally uniform sample, the reflectivity
$R(\theta,\lambda)$ is independent of $u$.
The reflected angular intensity is 
$I_{\mathrm{refl}}(\theta,\lambda)\propto
P_0(\theta)R(\theta,\lambda)$, and the angular centroid shift is
\begin{equation}
\Delta\theta_c(\lambda)
=
\langle\theta\rangle_{\mathrm{refl}}-\theta_0
=
\frac{
\displaystyle\int \delta\theta\,
P_0(\theta)R(\theta,\lambda)\,d\theta
}{
\displaystyle\int P_0(\theta)R(\theta,\lambda)\,d\theta
}.
\label{eq:dtheta_centroid}
\end{equation}
Hereafter, $\langle\cdot\rangle_{\mathrm{refl}}$ denotes an average over the normalized reflected joint distribution proportional to $P_0(u,\theta)R(\theta,\lambda)$. For quantities depending only on angle, this reduces to the angular average weighted by $P_0(\theta)R(\theta,\lambda)$. 
For a detector plane perpendicular to the nominal reflected
beam, the detected position satisfies (see  Fig.~\ref{fig:reflection_plane})
\begin{equation}
x-x_0
=
u +(L_{\mathrm{sd}}-s\cos\theta_0)\tan\delta\theta
\simeq u+L_{\mathrm{sd}}\delta\theta,
\label{eq:position_angle_mapping}
\end{equation}
where $x_0$ is the intersection of the
nominal reflected-beam axis with the detector, and
$L_{\mathrm{sd}}$ is the sample-to-detector distance.
The approximation assumes $|\delta\theta|\ll1$ and
$|s|/L_{\mathrm{sd}}\ll1$.

Write $\langle f\rangle_0=\iint f(u,\theta)P_0(u,\theta)\,du\,d\theta$
for an incident average. Relative to the centroid for angle-independent
reflectivity, Eq.~\eqref{eq:position_angle_mapping} gives
\begin{equation}
\Delta x_c\coloneq\langle x\rangle_{\mathrm{refl}}-\langle x\rangle_0
\simeq \langle u\rangle_{\mathrm{refl}}-\langle u\rangle_0
+L_{\mathrm{sd}}\Delta\theta_c.
\label{eq:centroid_decomposition}
\end{equation}
Since $R(\theta,\lambda)$ is independent of $u$, the mean projected
reflection position at each angle is the same before and after reflection: 
$m(\theta)\coloneq\langle u\mid\theta\rangle_0
=\langle u\mid\theta\rangle_{\mathrm{refl}}$. 
Averaging these conditional means over the reflected angular distribution gives
\begin{equation}
\langle u\rangle_{\mathrm{refl}}
=
\frac{\int m(\theta)\,P_0(\theta)R(\theta,\lambda)\,d\theta}
     {\int P_0(\theta)R(\theta,\lambda)\,d\theta}.
\label{eq:reflected_mean_position}
\end{equation}
We approximate $m(\theta)$ by a linear function of incidence angle,
\begin{equation}
m(\theta)\simeq\langle u\rangle_0+a(\theta-\theta_0),
\qquad
a=\frac{\operatorname{Cov}_0(u,\theta)}{\operatorname{Var}_0(\theta)}.
\label{eq:conditional_position_linear_mean}
\end{equation}
Substituting this approximation into Eq.~\eqref{eq:reflected_mean_position}
gives $\langle u\rangle_{\mathrm{refl}}-\langle u\rangle_0
\simeq a\Delta\theta_c$. Equation~\eqref{eq:centroid_decomposition} then gives 
\begin{equation}
\Delta x_c(\lambda)\simeq L\,\Delta\theta_c(\lambda),
\qquad L\coloneq L_{\mathrm{sd}}+a.
\label{eq:dx_centroid}
\end{equation}

Appendix~\ref{app:acceptance} shows how the slit and sample acceptance
determines $m(\theta)$ and its least-squares slope $a$.

\subsection{Second central moment and beam width}

The linear approximation gives an angular contribution 
$L^2\sigma_{\theta,\mathrm{refl}}^2$ to the detector-plane variance. 
Approximating the remaining spatial contribution by a constant gives 
\begin{equation}
\sigma_x^2(\lambda)
\simeq L^2\sigma_{\theta,\mathrm{refl}}^2(\lambda)
+\sigma_{x,\mathrm{base}}^2,
\label{eq:spatial_width_model}
\end{equation}
where $\sigma_{\theta,\mathrm{refl}}^2$ is the reflected angular
variance. The constant baseline approximates the variance from the
spread of reflection points at fixed angle and the detector resolution
(Appendix~\ref{app:second_moment}).

\subsection{Local behavior near reflectivity minima}
\label{subsec:single-layer-model}
The local analysis applies to any approximately quadratic reflectivity
minimum, regardless of the film structure.

We first consider the limit in which the reflectivity varies slowly
over the incident angular width, to clarify how its local slope
produces a centroid shift. 
For a symmetric incident angular distribution centered at $\theta_0$
with variance $\sigma_\theta^2$, expansion of $R(\theta,\lambda)$
gives, to leading order,

\begin{equation}
\Delta\theta_c
\simeq
\sigma_\theta^2
\left.
\frac{\partial}{\partial\theta}\ln R(\theta,\lambda)
\right|_{\theta_0}
=
\beta\sigma_\theta^2
\left.
\frac{d}{dq_z}\ln R(q_z)
\right|_{\bar q_z},
\label{eq:log_derivative_limit}
\end{equation}
where $\bar{q}_{z} \coloneq q_{z}(\theta_{0})$ and $\beta=\left. dq_z / d\theta\right|_{\theta_0} = (4\pi/\lambda) \cos\theta_0  $.
Thus, the centroid shift is sensitive to the logarithmic slope of the reflectivity. 
A positive reflectivity slope favours higher-angle rays and a negative slope favours lower-angle rays, 
explaining the observed sign reversal of the centroid shift across a reflectivity minimum.

The approximation in Eq.~\eqref{eq:log_derivative_limit} breaks down near a reflectivity zero, where $d\ln R/dq_z=R'/R$ becomes singular. 
We therefore retain the quadratic term and expand the reflectivity
near the $m$-th fringe minimum at $q_z=q_{z,m}$ as
\begin{equation}
R(q_z) \simeq R_{\min} + \frac{1}{2}R''(q_{z} - q_{z,m})^{2},
\label{eq:local_R}
\end{equation}
where $R_{\min}=R(q_{z,m})$ and 
$R''=R''(q_{z,m})$.  
Substituting this expansion into Eq.~\eqref{eq:dtheta_centroid}, and using the symmetry relations
$\langle \delta\theta\rangle_0=\langle \delta\theta^3\rangle_0=0$ yields an approximation that remains finite at the minimum, as derived in Appendix~\ref{app:first_moment}:
\begin{align}
\Delta x_c \simeq
\frac{2L\beta\sigma_\theta^2\,\Delta q_z}
     {\Delta q_z^2+D_q^2},
\qquad
D_q=\sqrt{\beta^2\sigma_\theta^2+\frac{2R_{\min}}{R''}},
\end{align}
where $\Delta q_z=\bar q_z-q_{z,m}$ and $\beta$ is evaluated at the reflectivity minimum and held constant over the local interval. The centroid shift reverses sign at $\Delta q_z=0$ and reaches its extrema at $\Delta q_z=\pm D_q$. 
The half-separation $D_q$ and the half-amplitude $M_x=(\Delta x_{c,+}-\Delta x_{c,-})/2$ satisfy 
\begin{equation}
M_xD_q=L\beta\sigma_\theta^2.
\end{equation}
For an ideal minimum ($R_{\min}=0$), $M_x=L\sigma_\theta$. If $L$ is known, the product $M_xD_q$ provides an estimate of the incident angular divergence from the centroid data without requiring separate estimates of $R_{\min}$ and $R''$ at each reflectivity minimum.

The width responds differently to the same angular selection. At an ideal minimum, $R_{\min}=0$, the reflected distribution is proportional to $(\delta\theta)^2P_0(\theta)$: angular components at the center are suppressed while components on either side remain. For a Gaussian incident angular distribution, Eq.~\eqref{eq:sigma_theta_appendix_ideal} gives
\begin{equation}
\sigma_{\theta,\mathrm{refl}}(\Delta q_z=0)
=\sqrt{3}\,\sigma_\theta.
\label{eq:central_width_enhancement}
\end{equation}
Thus the centroid vanishes at the center of the idealized minimum while the angular width is enhanced. The full local width expression, including the weaker narrowing on either side of the central peak, is derived in Appendix~\ref{app:second_moment}. 
The factor $\sqrt{3}$ follows from the Gaussian fourth moment, $\langle\delta\theta^4\rangle_0=3\sigma_\theta^4$.

\section{Quantitative comparison with experimental results}
\label{sec:experimental_results}

Figure~\ref{fig:tof-mu-sigma} compares the measured reflectivity,
centroid shift, and reflected-beam width with the model.

\subsection{Simultaneous fit of reflectivity and centroid shift}
We fitted the reflectivity and centroid data simultaneously using the
 single-layer Ni/Si reflectivity with N\'evot--Croce roughness
(Appendix~\ref{app:interface_roughness}) and the angular averages in
Eqs.~\eqref{eq:dtheta_centroid} and \eqref{eq:dx_centroid}. 
A common roughness value was used for the vacuum/Ni and Ni/Si interfaces.  
We modeled the incident angular distribution as Gaussian and fitted its 
standard deviation separately for each slit setting. 
We fixed the geometric coefficients $a_1=\qty{0.779}{\meter}$ and 
$a_2=\qty{1.380}{\meter}$ calculated by Eq.~\eqref{eq:effective_distance_a}
and the sample-detector distance $L_{\mathrm{sd}}=\qty{1.356}{\meter}$. The
wavelength-resolution convolution used the FWHM of the calculated pulse 
emission-time distribution of J-PARC MLF~\cite{MLFwebsite}. The fit included
a constant centroid offset $x_{\mathrm{offset}}$, a reflectivity scale,
and a constant reflectivity background. 
Table~\ref{tab:fit_parameters} lists the joint-fit results
and the fixed parameters used in the calculation.
The joint fit to the reflectivity and centroid data gives a reduced $\chi^2$ of 6.9.

The joint fit reproduces the sign reversals and the $q_z$ dependence of the centroid shifts.  
For $\theta_0=1.5^\circ$, $L=2.736$ m and the fitted 
$\sigma_\theta=\qty{0.435}{\milli\radian}$ give an ideal-minimum 
half-amplitude $M_x=L\sigma_\theta=1.19$ mm, consistent with the observed shift scale.

\begin{table}[htbp]
\centering
\caption{Parameters obtained from the joint fit to the reflectivity
$R$ and centroid shift $\Delta x_c$. 
The baseline width $\sigma_{x,\mathrm{base}}$ was fitted
separately to the $1.5^\circ$ width data with the joint-fit
parameters fixed. Parentheses give $1\sigma$ uncertainties.
}
\label{tab:fit_parameters}
\small
\begin{tabular}{llll}
\toprule
Parameter & Value & Unit & Description \\
\midrule
$d$ & \num{313.79(0.07)} & \unit{\angstrom}
    & film thickness \\
$q_{c1}$ & \num{0.02121(0.00001)} & \unit{\per\angstrom}
    & critical $q_z$ of Ni film \\
$\sigma_{\theta,1}$ & \num{0.401(0.002)} & \unit{\milli\radian}
    & angular spread at $\theta_0=1^\circ$ \\
$\sigma_{\theta,2}$ & \num{0.435(0.004)} & \unit{\milli\radian}
    & angular spread at $\theta_0=1.5^\circ$ \\
$\sigma_{\mathrm{rough}}$ & \num{4.76(0.14)} & \unit{\angstrom}
    & common interface roughness\\
scale & \num{0.8529(0.0024)} & --
    & reflectivity scale \\
$R_{\mathrm{bg}}$ & \num{5.13(0.30)e-5} & --
    & reflectivity background \\
$x_{\mathrm{offset}}$ & \num{0.973(0.002)} & \unit{\milli\meter}
    & constant centroid offset \\
\midrule
$\sigma_{x,\mathrm{base}}$ & \num{1.231(0.002)} & \unit{\milli\meter}
    & baseline width; separate fit \\
\midrule
$q_{c2}$ (fixed) & \num{0.0102} & \unit{\per\angstrom}
    & critical $q_z$ of Si substrate \\
$\theta_{0,1}$ (fixed) & \num{1.0} & $\unit{\degree}$
    & nominal angle for $q_z<\qty{0.05}{\per\angstrom}$ \\
$\theta_{0,2}$ (fixed) & \num{1.5} & $\unit{\degree}$
    & nominal angle for $q_z\geq\qty{0.05}{\per\angstrom}$ \\
$a_1$ (fixed) & \num{0.779} & \unit{\meter}
    & coefficient in $m(\theta)$ at $1^\circ$ \\
$a_2$ (fixed) & \num{1.380} & \unit{\meter}
    & coefficient in $m(\theta)$ at $1.5^\circ$ \\
$L_{\mathrm{sd}}$ (fixed) & \num{1.356} & \unit{\meter}
    & sample-to-detector distance \\
$L_{\mathrm{0d}}$ (fixed) & \num{23.64} & \unit{\meter}
    & source-to-detector distance \\
\bottomrule
\end{tabular}
\end{table}

\subsection{Reflected-beam width}
With the joint-fit parameters fixed, we fitted only the constant baseline
width $\sigma_{x,\mathrm{base}}$ to the $1.5^\circ$ width data
(Table~\ref{tab:fit_parameters}). The model captures the broadening
near the reflectivity minima, but systematic discrepancies remain,
particularly at low $q_z$ (Fig.~\ref{fig:tof-mu-sigma}, bottom panel).

Gaussian-fit centers and widths can differ from the exact moments
predicted by the model when the measured profiles are non-Gaussian.
The width model also replaces the angle-dependent contribution from
the spread of reflection points with a constant baseline, which may
contribute to the width residuals.

The N\'evot--Croce factor accounts for the effect of interface roughness
on specular reflectivity~\cite{RN797}, while off-specular scattering 
collected by the detector could also contribute to the measured width. 
Roughness can also produce diffuse scattering~\cite{RN798}, which can  
be enhanced near the critical angle~\cite{Yoneda1963, Mauri2018}.

\subsection{Sensitivity to angular divergence and interface roughness}
\label{subsec:roughness_comparison}

Although angular divergence and interface roughness both damp the
reflectivity fringes, their effects on the centroid shift can differ. 
To examine this distinction, we numerically calculate the 
reflectivity $R$, centroid shift
$\Delta x_c$, and beam width $\sigma_x$ for different angular
divergences and interface roughnesses.

\begin{figure}[htbp]
  \centering
  \includegraphics[width=8cm]{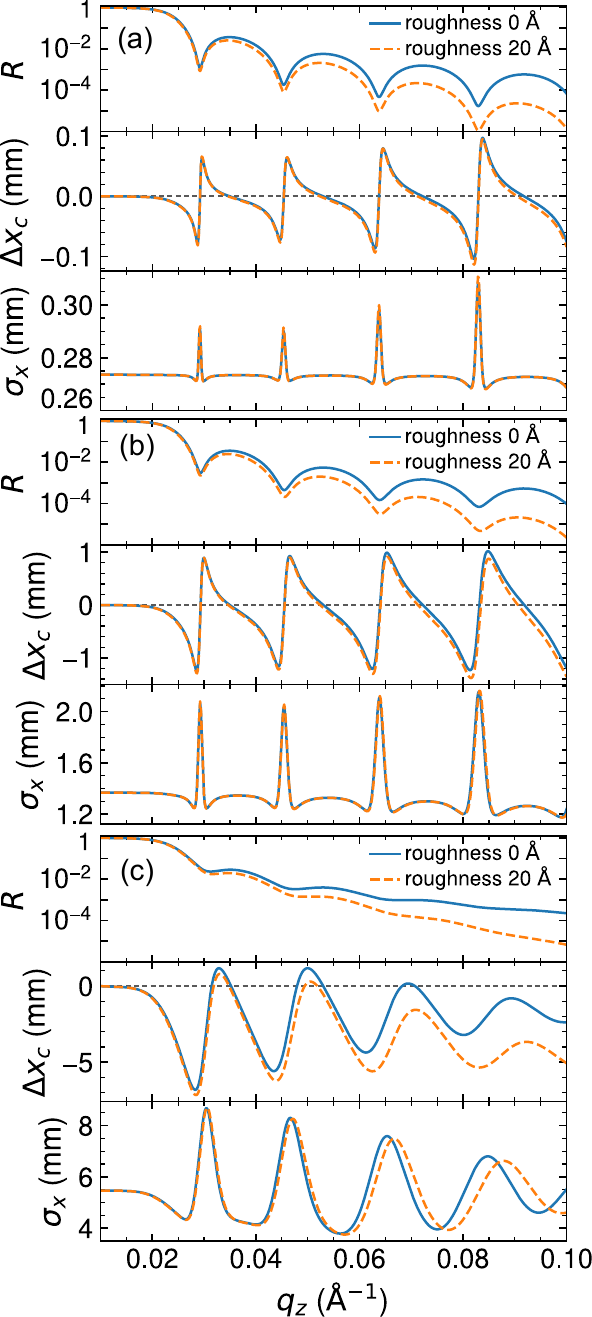}
   \caption{Effects of angular divergence and interface roughness. Calculated reflectivity $R$, centroid shift $\Delta x_c$, and beam width $\sigma_x$ are plotted as functions of $q_z$ for different incident angular divergences: (a) $\sigma_\theta = 0.1$ mrad, (b) $\sigma_\theta = 0.5$ mrad, and (c) $\sigma_\theta = 2.0$ mrad. Solid and dash-dotted curves show calculations for interface roughnesses of 0 and 20~\unit{\angstrom}, respectively. Except for the angular divergence and interface roughness, all parameters were fixed to the values listed in Table~\ref{tab:fit_parameters} for $\theta_{0}=1.5^{\circ}$. Only the angular contribution to the beam width is shown; the residual spatial width is omitted.}
  \label{fig:divergenceEffect}
\end{figure}

Figure~\ref{fig:divergenceEffect} shows the calculated $R$, $\Delta x_c$, and $\sigma_x$ profiles of the single-layer model for $\sigma_\theta = 0.1$, $0.5$, and $\qty{2.0}{\milli\radian}$. 
Interface roughnesses $0$ and $20~\text{\AA}$ are compared. 
The other instrumental and model parameters are those listed in Table~\ref{tab:fit_parameters}.
Interface roughness was incorporated using the N\'{e}vot--Croce factor (Eq.~\ref{eq:NCfactor}) within the specular-reflection model.

For $\sigma_\theta = 0.1$ and $\qty{0.5}{\milli\radian}$
(Figs.~\ref{fig:divergenceEffect}(a) and (b)), interface roughness
damps the reflectivity fringes at higher $q_z$, whereas its effects
on the centroid shift and beam broadening are comparatively small.
The different sensitivities suggest that centroid measurements can 
help constrain the angular divergence in a joint analysis under these conditions.

\section{Conclusions}
\label{sec:conclusions}

Time-of-flight measurements of specular neutron reflection from a thin 
film show millimetre-scale centroid shifts that reverse sign
across reflectivity minima.

The centroid shift depends on how the mean reflection position varies with 
incidence angle and thus generally involves the joint distribution $P_0(u,\theta)$. 
If this mean position varies approximately linearly with angle, 
the slope $a$ enters the effective distance $L=L_{\mathrm{sd}}+a$. 
Once $L$ is known, the shift can be calculated by integrating over angle alone, 
with the angular distribution $P_0(\theta)$ weighted by the reflectivity.

A joint fit describes the reflectivity
and centroid data with shared sample and beam parameters. The second-moment
model captures the broadening near the minima, with residual discrepancies
in the measured widths. The centroid shifts provide a complementary
constraint on the effective angular spread.

\section*{Acknowledgments}
The authors thank K. Taketani for preliminary data analysis.
The neutron scattering experiment at J-PARC MLF BL06 was approved by
the Neutron Scattering Program Advisory Committee of IMSS, KEK
(Proposal No. 2024S07).
This work was partly supported by JSPS KAKENHI Grant Numbers JP23K23274 and JP24K08298.

\section*{Data availability}
The experimental data in this article are available from the authors upon reasonable request.

\section*{Conflict of interest}
The authors declare no competing interests.

\appendix

\numberwithin{equation}{section}

\section{Calculation of the position--angle acceptance}
\label{app:acceptance}

\begin{figure}[htbp]
\centering
\includegraphics[width=10cm]{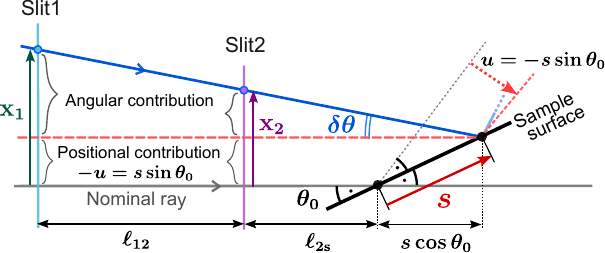}
\caption{Geometry used to calculate the slit passage positions
$\mathrm{x}_1$ and $\mathrm{x}_2$ for a ray with angular deviation
$\delta\theta$ reflected at a displacement $s$ along the sample.
The projected displacement is $u=-s\sin\theta_0$.
Angles are exaggerated for clarity.}
\label{fig:slit_passage}
\end{figure}

The effective distance $L=L_{\mathrm{sd}}+a$ of 
Eq.~\eqref{eq:dx_centroid} depends on how the mean
reflection position changes with incidence angle. To determine $a$
from the beam geometry, we find the range of reflection positions
allowed by the slits and the finite sample at each incidence angle.

We consider two centered rectangular slits of widths $w_1$ and
$w_2$, separated by $\ell_{12}$. The downstream slit is located
a distance $\ell_{2\mathrm{s}}$ upstream of the sample center,
measured along the nominal incident-beam axis. We assume independent
uniform illumination of the two slit openings.

Let $\mathrm{x}_1$ and $\mathrm{x}_2$ denote the transverse passage
positions at the upstream and downstream slits, respectively. Their
positive direction is the projection of positive $s$ onto the
transverse incident-beam direction. For a reflection point displaced
by $s$ along the sample, the transverse offset is
$s\sin\theta_0=-u$. The distance from the downstream slit to that
point, projected along the nominal incident direction, is
$\ell_{2\mathrm{s}}+s\cos\theta_0$.
Tracing the incident ray from the sample back to the two slits
in Fig.~\ref{fig:slit_passage} gives
\begin{align}
\mathrm{x}_1
&=-u+(\ell_{12}+\ell_{2\mathrm{s}}+s\cos\theta_0)\tan\delta\theta,\\
\mathrm{x}_2
&=-u+(\ell_{2\mathrm{s}}+s\cos\theta_0)\tan\delta\theta.
\end{align}
Substituting $s=-u/\sin\theta_0$ gives
\begin{align}
\mathrm{x}_1
&=-c(\delta\theta)u+(\ell_{12}+\ell_{2\mathrm{s}})\tan\delta\theta,\\
\mathrm{x}_2
&=-c(\delta\theta)u+\ell_{2\mathrm{s}}\tan\delta\theta,
\end{align}
where
\begin{equation}
c(\delta\theta)=1+\cot\theta_0\tan\delta\theta
\end{equation}
relates changes in $u$ to changes in the slit passage positions
at fixed angle. For the angular range considered here,
$c(\delta\theta)>0$.

At each angle, the slit conditions $|\mathrm{x}_i|\leq w_i/2$
define two allowed intervals in $u$. The upstream slit requires
\begin{equation}
\frac{(\ell_{12}+\ell_{2\mathrm{s}})\tan\delta\theta-w_1/2}
     {c(\delta\theta)}
\leq u\leq
\frac{(\ell_{12}+\ell_{2\mathrm{s}})\tan\delta\theta+w_1/2}
     {c(\delta\theta)}.
\end{equation}
The downstream interval follows by replacing
$\ell_{12}+\ell_{2\mathrm{s}}$ with $\ell_{2\mathrm{s}}$
and $w_1$ with $w_2$. A centered sample of length $S$
also requires
\begin{equation}
|u|\leq \frac{S\sin\theta_0}{2}.
\end{equation}
The intersection of these three intervals gives the accepted range
$[u_-(\theta),u_+(\theta)]$. At each accepted angle, the conditional
distribution $P_0(u\mid\theta)$ is uniform over this interval,
as shown below.

\begin{figure}[tbp]
\centering
\includegraphics[width=8cm]{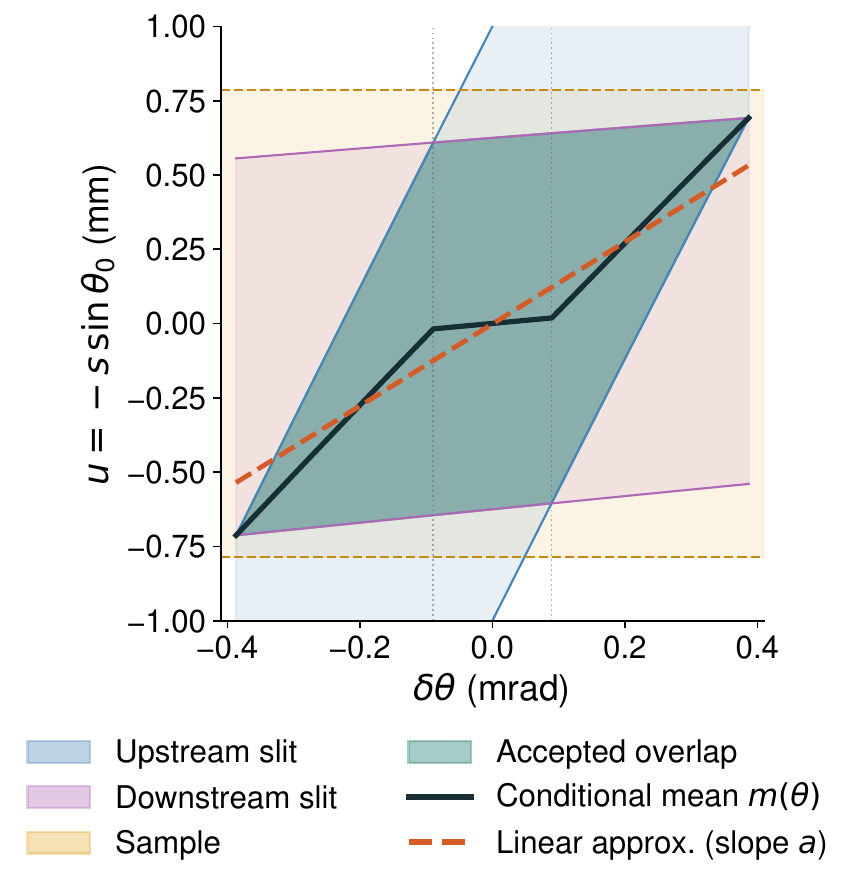}
\caption{Position--angle acceptance for the $1.5^\circ$ slit setting.
The shaded regions show the constraints imposed by the two slits and
the finite sample length. Their intersection defines the accepted
region. The solid line shows the conditional mean $m(\theta)$, and
the dashed line shows its linear approximation with slope $a$.
Vertical dotted lines mark changes in the edges that bound the
accepted interval in $u$. The slit widths are $w_1=\qty{2.0}{mm}$
and $w_2=\qty{1.25}{mm}$, with $\ell_{12}=\qty{4.2}{m}$ and
$\ell_{2\mathrm{s}}=\qty{0.2}{m}$. The sample length is
$S=\qty{60}{mm}$.}
\label{fig:DuMond_diagram}
\end{figure}

At each accepted angle, the mean projected reflection position is
\begin{align}
m(\theta)
&\coloneq \langle u\mid\theta\rangle_0
 = \frac{\int u\,P_0(u,\theta)\,\mathrm{d}u}{P_0(\theta)}
 \nonumber\\
&= \frac{1}{u_+-u_-}\int_{u_-}^{u_+}u\,\mathrm{d}u
 = \frac{u_-(\theta)+u_+(\theta)}{2}.
\end{align}
Figure~\ref{fig:DuMond_diagram} shows the resulting acceptance region
and $m(\theta)$. Changes in slope occur where a different slit or
sample edge sets one of the boundaries.

Under uniform illumination, the number of rays is proportional to
$d\mathrm{x}_1\,d\mathrm{x}_2$. Transforming to $u$ and $\theta$
gives
\begin{equation}
d\mathrm{x}_1\,d\mathrm{x}_2
=\left|\frac{\partial(\mathrm{x}_1,\mathrm{x}_2)}
                  {\partial(u,\theta)}\right|du\,d\theta
=\ell_{12}\,c(\delta\theta)\sec^2(\delta\theta)\,du\,d\theta.
\end{equation}
The factor $\sec^2(\delta\theta)$ follows from
$\mathrm{x}_1-\mathrm{x}_2=\ell_{12}\tan\delta\theta$.
Since the Jacobian is independent of $u$, the conditional
distribution is uniform over the accepted interval. Integrating
over that interval gives
\begin{equation}
P_0(\theta)\propto
\bigl[u_+(\theta)-u_-(\theta)\bigr]\,
c(\delta\theta)\sec^2(\delta\theta).
\end{equation}
We set $P_0(\theta)=0$ where the intersection is empty and
normalize the distribution so that $\int P_0(\theta)\,d\theta=1$.

The incident mean angle and position are then
\begin{equation}
\langle\theta\rangle_0=\int\theta P_0(\theta)\,d\theta,
\qquad
\langle u\rangle_0=\int m(\theta)P_0(\theta)\,d\theta.
\end{equation}
The slope $a$ in Eq.~\eqref{eq:conditional_position_linear_mean}
is obtained from
\begin{equation}
a=
\frac{\displaystyle
\int(\theta-\langle\theta\rangle_0)
    [m(\theta)-\langle u\rangle_0]P_0(\theta)\,d\theta}
{\displaystyle
\int(\theta-\langle\theta\rangle_0)^2P_0(\theta)\,d\theta}.
\end{equation}
The dashed line in Fig.~\ref{fig:DuMond_diagram} shows the
corresponding least-squares approximation,
$m(\theta)\simeq\langle u\rangle_0
+a(\theta-\langle\theta\rangle_0)$,
weighted by the incident angular distribution. For the geometry
considered here, the positive slope increases the effective
distance to the detector.

With independent uniform illumination of both slits and no sample
clipping, the slope reduces to
\begin{equation}
a=\ell_{2\mathrm{s}}+\ell_{12}\frac{w_2^2}{w_1^2+w_2^2}.
\label{eq:effective_distance_a}
\end{equation}

\section{Zeroth moment: reflectivity}
\subsection{Single-layer reflectivity and local expansion near a fringe minimum}
\label{app:single_layer_substrate}
We consider a single layer on a semi-infinite substrate.  Let
\begin{equation}
q_1=\sqrt{q_z^2-q_{c1}^2},
\qquad
q_2=\sqrt{q_z^2-q_{c2}^2}
\end{equation}
denote the normal momentum transfers in the layer and substrate, respectively, where
$q_{c1}$ and $q_{c2}$ are the corresponding
critical momentum transfers. 
The reflection amplitude of a single layer of thickness $d$ on a semi-infinite substrate can be written as~\cite{RN795, IntTableCrys}
\begin{equation}
r(q_z)
=
\frac{r_{01}+r_{12}e^{iq_1 d}}
{1+r_{01}r_{12}e^{iq_1 d}},
\label{eq:slab_substrate_r_appendix}
\end{equation}
where
\begin{equation}
 r_{01}=\frac{q_z-q_1}{q_z+q_1}, \quad r_{12}=\frac{q_1-q_2}{q_1+q_2}.
\end{equation}
The reflectivity is
\begin{equation}
R(q_z)=|r(q_z)|^2.
\label{eq:slab_substrate_R_appendix}
\end{equation}
We define the numerator and denominator of the reflection amplitude as
\begin{equation}
N(q_z)=r_{01}+r_{12}e^{iq_1 d},
\qquad
D(q_z)=1+r_{01}r_{12}e^{iq_1 d}.
\label{eq:ND_appendix}
\end{equation}
A sharp reflectivity minimum occurs when destructive interference makes $N(q_z)$ small. 
In the ideal case $N(q_z)=0$, the minimum position $q_{z,m}$ satisfies
\begin{equation}
r_{01,m}+r_{12,m}e^{iq_{1,m}d}=0,
\label{eq:min_condition_substrate_appendix}
\end{equation}
where $q_{1,m}=q_1(q_{z,m})$, $r_{01,m}=r_{01}(q_{z,m})$, and $r_{12,m}=r_{12}(q_{z,m})$. 
For a symmetric vacuum/layer/vacuum model, this condition reduces to $q_{1,m}d=2n\pi$.

Near the minimum, we write
\begin{equation}
q_z=q_{z,m}+\delta q_z, 
\label{eq:q_expand_substrate_appendix}
\end{equation}
where $\delta q_z$ is the local deviation from the $m$-th minimum. 
When the angular distribution around $\theta_0$ is included, this deviation is expressed as
\begin{equation}
\delta q_z \simeq
\Delta q_z+\beta(\theta-\theta_0),
\qquad
\Delta q_z\coloneq \bar q_z-q_{z,m},
\end{equation}
with $\bar q_z=q_z(\theta_0)$ and $\beta=\left. dq_z/d\theta\right|_{\theta_0}
=(4\pi/\lambda)\cos\theta_0 $. 
Thus, $\Delta q_z$ denotes the detuning at the central incident angle.
The expansion in angle is retained to first order. For local line-shape
estimates in a wavelength scan, $\beta$ is evaluated at the minimum
and treated as constant over the interval considered.

Expanding the normal momentum transfer in the layer gives 
\begin{equation}
q_1(q_z)=q_{1,m}+q_{1,m}'\delta q_z+O(\delta q_z^2),
\label{eq:q1_expand_substrate_appendix}
\end{equation}
with
\begin{equation}
q_{1,m}'
=
\left.\frac{dq_1}{dq_z}\right|_{q_z=q_{z,m}}
=
\frac{q_{z,m}}{q_{1,m}}.
\label{eq:q1mprime_substrate_appendix}
\end{equation}

Expanding the numerator around $q_{z,m}$ gives
\begin{equation}
N(q_z)
=
N(q_{z,m})+N_m'\delta q_z+O(\delta q_z^2).
\label{eq:N_expand_substrate_appendix}
\end{equation}
For $N(q_{z,m})=0$, 
\begin{equation}
N(q_z)\simeq N_m'\delta q_z.
\label{eq:N_linear_substrate_appendix}
\end{equation}
The derivative $N_m'$ is given by
\begin{equation}
N_m'
=
\left.
\left[
r_{01}'
+
r_{12}'e^{iq_1d}
+
i q_{1}'  d r_{12}e^{iq_{1} d}
\right]
\right|_{q_z=q_{z,m}} .
\label{eq:Nprime_substrate_appendix}
\end{equation}
The last term represents the variation of the film propagation phase, while the first two terms arise from the $q_z$-dependence of the interface Fresnel coefficients.

The denominator of Eq.~\eqref{eq:slab_substrate_r_appendix} remains finite at a simple minimum and may be replaced, to leading order, by its value at $q_z=q_{z,m}$:
\begin{equation}
D(q_z)\simeq D_m
=
1+r_{01,m}r_{12,m}e^{iq_{1,m}d}.
\label{eq:D_expand_substrate_appendix}
\end{equation}
Thus the reflection amplitude becomes
\begin{equation}
r(q_z)
\simeq
\frac{N_m'}{D_m}\delta q_z,
\label{eq:r_linear_substrate_appendix}
\end{equation}
so that the reflectivity is quadratic in $\delta q_z$: $
R(q_z)\simeq A_m(\delta q_z)^2,
$ 
with
\begin{equation}
A_m
=
\left|
\frac{N_m'}{D_m}
\right|^2
=\frac{1}{2}R''(q_{z,m}).
\label{eq:Am_substrate_appendix}
\end{equation}
When the $q_z$-dependence of $r_{01}$ and $r_{12}$ is slow compared with that of the film phase $q_{1} d$, the phase-derivative term in Eq.~\eqref{eq:Nprime_substrate_appendix} gives the dominant contribution. In particular, the contribution from $r'_{12}$ is negligible when $|r'_{12}/r_{12}| \ll |q_{1}' d|$. Under this approximation,
\begin{equation}
A_m
\simeq
\left|
\frac{
i r_{12,m} q_{1,m}' d e^{iq_{1,m}d}
}{
1+r_{01,m}r_{12,m}e^{iq_{1,m}d}
}
\right|^2 .
\label{eq:Am_phase_dominant_appendix}
\end{equation}

In practice, interface roughness, absorption, or asymmetry may lift the
minimum. Expanding about the actual minimum then gives
\begin{equation}
R(q_z)\simeq R_{\min}+A_m (\delta q_z)^2.
\label{eq:R_quad_lifted_substrate_appendix}
\end{equation}
The expression 
$A_m=|N_m'/D_m|^2$ in Eq.~\eqref{eq:Am_substrate_appendix}
applies specifically to an ideal zero of the reflection amplitude.

\subsection{Effect of beam divergence}
The same local model also describes the effect of beam divergence on the measured reflectivity itself. 
We consider a symmetric incident angular distribution $P_0(\theta)$
centered at $\theta_0$, with variance $\sigma_\theta^2$, together with
the local quadratic form
\begin{equation}
R(\theta,\lambda)
\simeq
R_{\min}
+
A_m\left[\Delta q_z+\beta(\theta-\theta_0)\right]^2 . 
\label{eq:R_theta_local_appendix}
\end{equation}
The measured reflectivity is given by the zeroth moment of the reflected angular distribution:
\begin{equation}
R_{\rm obs}(\theta_0,\lambda)
=
\int P_0(\theta)
R(\theta,\lambda)\,d\theta .
\label{eq:Robs_theta_appendix}
\end{equation}

For quantities depending only on $\theta$, the incident average is
taken over the angular marginal $P_0(\theta)$.
For a symmetric distribution centered at $\theta_0$, which gives 
$
\langle \delta\theta\rangle_0=0,
$ 
$\langle \delta\theta^2\rangle_0=\sigma_\theta^2,
$ 
one obtains
\begin{equation}
R_{\rm obs}(\theta_0,\lambda)
=
R_{\min}
+
A_m\left(\Delta q_z^2+\beta^2\sigma_\theta^2\right).
\label{eq:Robs_local_appendix}
\end{equation}
Thus beam divergence lifts the apparent reflectivity minimum by an amount $A_m\beta^2\sigma_\theta^2$. 

\subsection{Effect of interface roughness}
\label{app:interface_roughness}
Interface roughness can be included in the same local framework by replacing the interface reflection coefficients $r_{ij}$ with roughness-modified ones,
\begin{equation}
 \tilde{r}_{ij}=r_{ij}F_{ij},  \qquad F_{ij}=\exp\left(-\frac{1}{2}q_{i} q_{j} \sigma_{ij}^{2}\right),
 \label{eq:NCfactor}
\end{equation}
where $q_0\equiv q_z$ and $F_{ij}$ is the N\'{e}vot--Croce damping
factor for interface $ij$.
The single-layer reflection amplitude then has the same form as before, with $\tilde{r}_{01}$ and $\tilde{r}_{12}$. 
The local expansion is taken about the corresponding minimum,
\begin{equation}
R(q_z)\simeq \tilde{R}_{\min}
+ \tilde{A}_{m}(q_z-\tilde q_{z,m})^2.
\label{eq:roughness_localform_appendix}
\end{equation}
Roughness modifies the minimum intensity and curvature and may also
shift the position of the minimum. The local moment formulas retain
the same form with these quantities re-evaluated.

\section{First moment: centroid shift}
\label{app:first_moment}
The angular centroid shift is defined as the first moment of the reflected angular distribution about the nominal incident angle $\theta_0$:
\begin{equation}
\Delta\theta_c
=
\frac{
\displaystyle \int (\theta-\theta_0)P_0(\theta)R(\theta,\lambda)\,d\theta
}{
\displaystyle \int P_0(\theta)R(\theta,\lambda)\,d\theta
}.
\label{eq:dtheta_centroid_appendix}
\end{equation}
Only symmetry and the stated finite moments are needed for the following
centroid result; a Gaussian incident distribution is not required.
The symmetry of the incident angular distribution gives
$
\langle \delta\theta\rangle_0 = \langle \delta\theta^3\rangle_0=0,$ 
$\langle \delta\theta^2\rangle_0 = \sigma_\theta^2.$   
The numerator of Eq.~\eqref{eq:dtheta_centroid_appendix} is then
\begin{align}
N &=
\int \delta\theta\,P_0(\theta)\left[R_{\min}+A_m(\Delta q_z+\beta \delta\theta)^2\right]d\theta \notag \\
&=
2A_m\Delta q_z\beta\sigma_\theta^2.
\label{eq:N_appendix_result}
\end{align}
The denominator is the zeroth moment derived in Eq.~\eqref{eq:Robs_local_appendix},
\begin{align}
D &=
\int P_0(\theta)\left[R_{\min}+A_m(\Delta q_z+\beta \delta\theta)^2\right]d\theta \notag \\
 &=
R_{\min}+A_m\left(\Delta q_z^2+\beta^2\sigma_\theta^2\right).
\label{eq:D_appendix_result}
\end{align}
Therefore,
\begin{equation}
\Delta \theta_c
=
\frac{N}{D}
=
\frac{2A_m\Delta q_z\beta\sigma_\theta^2}
{R_{\min}+A_m\left(\Delta q_z^2+\beta^2\sigma_\theta^2\right)}.
\label{eq:dtheta_appendix_general}
\end{equation}

For an ideal minimum where $R_{\min}=0$, the angular centroid shift reduces to
\begin{equation}
\Delta \theta_{c} =
\frac{2\,\beta\sigma_\theta^2\,\Delta q_z}
{\Delta q_z^2+\beta^2\sigma_\theta^2}.
\label{eq:dx_appendix_ideal}
\end{equation}

\section{Second moment: beam profile width}
\label{app:second_moment}

The second central moment of the reflected angular distribution describes the reflected beam width. 
It is defined as
\begin{equation}
\sigma_{\theta,\mathrm{refl}}^{2}
= \frac{
\displaystyle \int \left(\theta-\langle\theta\rangle_{\mathrm{refl}}\right)^2
P_0(\theta)\,R(\theta,\lambda)\,d\theta
}{
\displaystyle \int P_0(\theta)\,R(\theta,\lambda)\,d\theta
},
\label{eq:mu2_theta_def_appendix}
\end{equation}
Its angular contribution to the detector width is given by 
$L\,\sigma_{\theta,\mathrm{refl}}.$

For completeness, we consider the spatial variance at the detector
using the conditional mean and variance of the reflection-point
coordinate at a fixed incidence angle.
The conditional variance is defined as
\begin{equation}
v(\theta)
\coloneq
\operatorname{Var}_0(u\mid\theta)
=
\int [u-m(\theta)]^2
P_0(u\mid\theta)\,\mathrm{d}u,
\end{equation}
which in general depends on the incidence angle $\theta$.
For the uniform conditional distribution considered in
Appendix~\ref{app:acceptance}, this variance is given by
\begin{equation}
v(\theta)
=
\frac{[u_+(\theta)-u_-(\theta)]^2}{12}.
\end{equation}

The mean detected position at a fixed incidence angle is
\begin{equation}
\langle x\mid\theta\rangle_{\mathrm{refl}}
=
x_0+m(\theta)+L_{\mathrm{sd}}\delta\theta,
\end{equation}
where $m(\theta)=\langle u \mid \theta \rangle_0$ is the 
conditional mean of the reflection-point coordinate $u$.
Since $R(\theta,\lambda)$ is independent of $u$,
this conditional mean remains unchanged upon reflection.

Even at a fixed angle, the detected position has a finite
spread due to the distribution of reflection points
and the detector spatial resolution.
Assuming an independent detector response with zero mean
and variance $\sigma_{\mathrm{det}}^2$, we have
\begin{equation}
\operatorname{Var}_{\mathrm{refl}}(x\mid\theta)
=
v(\theta)+\sigma_{\mathrm{det}}^2.
\end{equation}
The total spatial variance consists of two contributions:
the variance of the conditional mean positions over the
reflected angular distribution, and the average of the
conditional spatial variances.
According to the law of total variance,
\begin{equation}
\sigma_x^2
=
\operatorname{Var}_{\mathrm{refl}}
\left[\langle x\mid\theta\rangle_{\mathrm{refl}}\right]
+
\left\langle
\operatorname{Var}_{\mathrm{refl}}(x\mid\theta)
\right\rangle_{\mathrm{refl}}.
\end{equation}
Substituting the expressions above gives
\begin{align}
\sigma_x^2
=
\operatorname{Var}_{\mathrm{refl}}
\left[m(\theta)+L_{\mathrm{sd}}\delta\theta\right]
+
\frac{\displaystyle\int v(\theta)P_0(\theta)
R(\theta,\lambda)\,\mathrm{d}\theta}
{\displaystyle\int P_0(\theta)
R(\theta,\lambda)\,\mathrm{d}\theta}
+\sigma_{\mathrm{det}}^2.
\label{eq:total_spatial_variance_appendix}
\end{align}

Using the linear approximation to the conditional mean
$m(\theta)$ in Eq.~\eqref{eq:conditional_position_linear_mean},
the first term reduces to
$L^2\sigma_{\theta,\mathrm{refl}}^2$, giving
\begin{equation}
\sigma_x^2
\simeq
L^2\sigma_{\theta,\mathrm{refl}}^2
+\langle v(\theta)\rangle_{\mathrm{refl}}
+\sigma_{\mathrm{det}}^2.
\end{equation}
In the present analysis, we further approximate the residual
spatial contribution
$\langle v(\theta)\rangle_{\mathrm{refl}}
+\sigma_{\mathrm{det}}^2$
by a constant $\sigma_{x,\mathrm{base}}^2$, yielding Eq.~\eqref{eq:spatial_width_model}.

Using the same notation as above, the reflected mean is
\begin{equation}
\langle \delta\theta\rangle_{\mathrm{refl}}
=
\frac{2A_m\Delta q_z\beta\sigma_\theta^2}
{R_{\min}+A_m\left(\Delta q_z^2+\beta^2\sigma_\theta^2\right)}.
\label{eq:u_mean_appendix}
\end{equation}
The reflected second raw moment is
\begin{equation}
\langle \delta\theta^2\rangle_{\mathrm{refl}}
=
\frac{
\displaystyle \int (\delta\theta)^2 P_0(\theta)\left[R_{\min}+A_m(\Delta q_z+\beta \delta\theta)^2\right]d\theta
}{
\displaystyle \int P_0(\theta)\left[R_{\min}+A_m(\Delta q_z+\beta \delta\theta)^2\right]d\theta
}.
\label{eq:u2_raw_appendix_def}
\end{equation}
For the Gaussian angular distribution adopted in the present numerical
analysis,
\begin{equation}
P_0(\theta)=
\frac{1}{\sqrt{2\pi}\sigma_\theta}
\exp\!\left[-\frac{(\theta-\theta_0)^2}{2\sigma_\theta^2}\right],
\label{eq:gaussian_P_appendix}
\end{equation}
the relevant moments are
\[
\langle \delta\theta^2\rangle_0=\sigma_\theta^2,
\qquad
\langle \delta\theta^3\rangle_0=0,
\qquad
\langle \delta\theta^4\rangle_0=3\sigma_\theta^4.
\]
Substitution gives
\begin{equation}
\langle \delta\theta^2\rangle_{\mathrm{refl}}
=
\frac{
R_{\min}\sigma_\theta^2
+
A_m\left(
\Delta q_z^2\sigma_\theta^2+3\beta^2\sigma_\theta^4
\right)
}{
R_{\min}+A_m\left(\Delta q_z^2+\beta^2\sigma_\theta^2\right)
}.
\label{eq:u2_raw_appendix}
\end{equation}

The second central moment, or variance, is therefore
\begin{align}
&\sigma_{\theta,\mathrm{refl}}^{2} = \langle \delta\theta^2\rangle_{\mathrm{refl}} - \langle \delta\theta\rangle_{\mathrm{refl}}^2 \notag \\
 = &\frac{ R_{\min}\sigma_\theta^2 +
A_m\left( \Delta q_z^2\sigma_\theta^2+3\beta^2\sigma_\theta^4
\right)
}{R_{\min}+A_m\left(\Delta q_z^2+\beta^2\sigma_\theta^2\right)} - \left[ \frac{2A_m\Delta q_z\beta\sigma_\theta^2}
{R_{\min}+A_m\left(\Delta q_z^2+\beta^2\sigma_\theta^2\right)}
\right]^2.
\label{eq:mu2_appendix_general}
\end{align}
For an ideal minimum with $R_{\min}=0$, the Gaussian fourth moment
$\langle\delta\theta^4\rangle_0=3\sigma_\theta^4$ gives
\begin{equation}
\sigma_{\theta,\mathrm{refl}}
=
\sigma_\theta
\sqrt{
\frac{\Delta q_z^4+3\beta^4\sigma_\theta^4}
{\left(\Delta q_z^2+\beta^2\sigma_\theta^2\right)^2}
}.
\label{eq:sigma_theta_appendix_ideal}
\end{equation}
In contrast to the centroid shift, Eq.~\eqref{eq:sigma_theta_appendix_ideal} is an even function of $\Delta q_z$ and exhibits a symmetric peak-like enhancement centered at $\Delta q_z=0$, where $
\sigma_{\theta,\mathrm{refl}}=\sqrt{3}\,\sigma_\theta$. 
Although this result is obtained for an ideal minimum, $R_{\min}=0$, it captures the peak-like broadening observed around the reflectivity minima in Fig.~\ref{fig:tof-mu-sigma} with the correct order of magnitude. 
For the angular contribution, this estimate gives 
$ \sqrt{3}L\sigma_\theta
\simeq\qty{2.1}{mm}$ 
for $\sigma_\theta=\qty{0.435}{mrad}$ and
$L=\qty{2.736}{m}$. 

A closer inspection of the bottom panel of Fig.~\ref{fig:tof-mu-sigma} 
reveals a slight beam narrowing on both sides of the peak.
This behavior is also captured by Eq.~\eqref{eq:sigma_theta_appendix_ideal}.
Introducing the dimensionless detuning
\begin{equation}
\eta \coloneq \frac{\Delta q_z}{\beta\sigma_\theta},
\end{equation}
the normalized variance can be written as
\begin{equation}
\frac{\sigma_{\theta,\mathrm{refl}}^{2}}{\sigma_{\theta}^{2}}
=
\frac{\eta^{4}+3}{\left(1+\eta^{2}\right)^{2}}
=
1+
\frac{2\left(1-\eta^{2}\right)}
{\left(1+\eta^{2}\right)^{2}}.
\label{eq:sigma_eta}
\end{equation}
The sign of the second term immediately shows that the reflected
distribution is broader than the incident distribution for
$\lvert\eta\rvert<1 $, has the same width at
$\lvert\eta\rvert=1 $, and becomes narrower for
$\lvert\eta\rvert>1 $.
The stationary points are located at $\eta=0$ and $\lvert\eta\rvert=\sqrt{3}$. 
Since the central point $ \eta=0 $ corresponds to the previously discussed maximum, the width reaches its minimum at $ \lvert\eta\rvert=\sqrt{3} $, where 
$\sigma_{\theta,\mathrm{refl}}
=
(\sqrt{3} / 2)\sigma_\theta. 
$
Within this local model, for larger detuning the reflected width approaches
the incident width  $\sigma_{\theta,\mathrm{refl}} \to \sigma_{\theta}$  from below as $\lvert\eta\rvert\to\infty$.

\bibliographystyle{unsrtnat}
\bibliography{mybib}

\end{document}